\documentclass[conference]{IEEEtran}

\usepackage{epsfig} \usepackage{amsmath} \usepackage[linktoc=page]{hyperref}
\usepackage[nameinlink]{cleveref}
\usepackage{cite}
\usepackage{subcaption}
\usepackage[misc]{ifsym}

\makeatletter
\def\thanks#1{\protected@xdef\@thanks{\@thanks
		\protect\footnotetext{#1}}}
\makeatother

\title{\LARGE \bf
Modelling upper-limb task-space motion trajectories via elliptic paths and dynamical-system-generated velocity profiles}

\author{Tim Sziburis$^{1,2,3}$, Susanne Blex$^{2,4}$, Tobias Glasmachers$^{1}$, and Ioannis Iossifidis$^{2}$
\thanks{$^{1}$ Institute for Neural Computation, Ruhr University Bochum, Germany}\thanks{$^{2}$ Institute of Computer Science, Ruhr West University of Applied Sciences, Mülheim an der Ruhr, Germany}\thanks{$^{3}$ Faculty of Electrical Engineering and Information Technology, Ruhr University Bochum, Germany}\thanks{$^{4}$ Faculty of Physics and Astronomy, Ruhr University Bochum, Germany}
}

\begin{document}
\maketitle
\thispagestyle{empty}
\pagestyle{empty}

\begin{abstract}
We present a novel model for human upper-limb movements in 3D task-space. Its suitability is demonstrated in an easily reproducible center-out task of transporting an object over a table, providing an averaged positional precision of about 2 mm when fitting for 31 persons. It is based on plane-rotated elliptical paths and skewed bell-shaped velocity profiles generated by a dynamical system. With 8--9 parameters and low complexity, it is appropriate for resource-constrained and embedded applications, as needed in portable diagnosis systems of disorder/therapy state or in human-robot interaction for planning and control in (tele-)rehabilitation and prosthetics.
\end{abstract}

\section{INTRODUCTION}
Understanding human motion generation is inevitable for movement disorder diagnosis and personalized rehabilitation solutions. Model-based approaches for motion analysis can specifically lead to fulfilling patient and therapist needs due to their more distinct explainability in comparison to pure data-based schemes\cite{ICNR2024}. We propose a technique for modelling upper-limb task-space movements, which is characterized by precision, robustness, and reduced complexity in a given task, providing real-time capability and resource-efficiency for embedded systems. It may be applied in motion planning and control of robotic devices, such as prosthetic arms, or in rehabilitation and tele-therapy when training movements with haptic devices, for example, to more precisely predict or mimic human behavior, leading to higher user acceptance by increasing naturalistic proprioception. Analyzing deviations from the model can help investigate movement disorders and evaluate rehabilitation state. A model-based differentiation of persons and their inherent characteristics can lead towards improved pathological analysis, extending data-based approaches.

\begin{figure}
	\centering
	\begin{minipage}{.48\linewidth}
		\centering
		\includegraphics[width=1\linewidth]{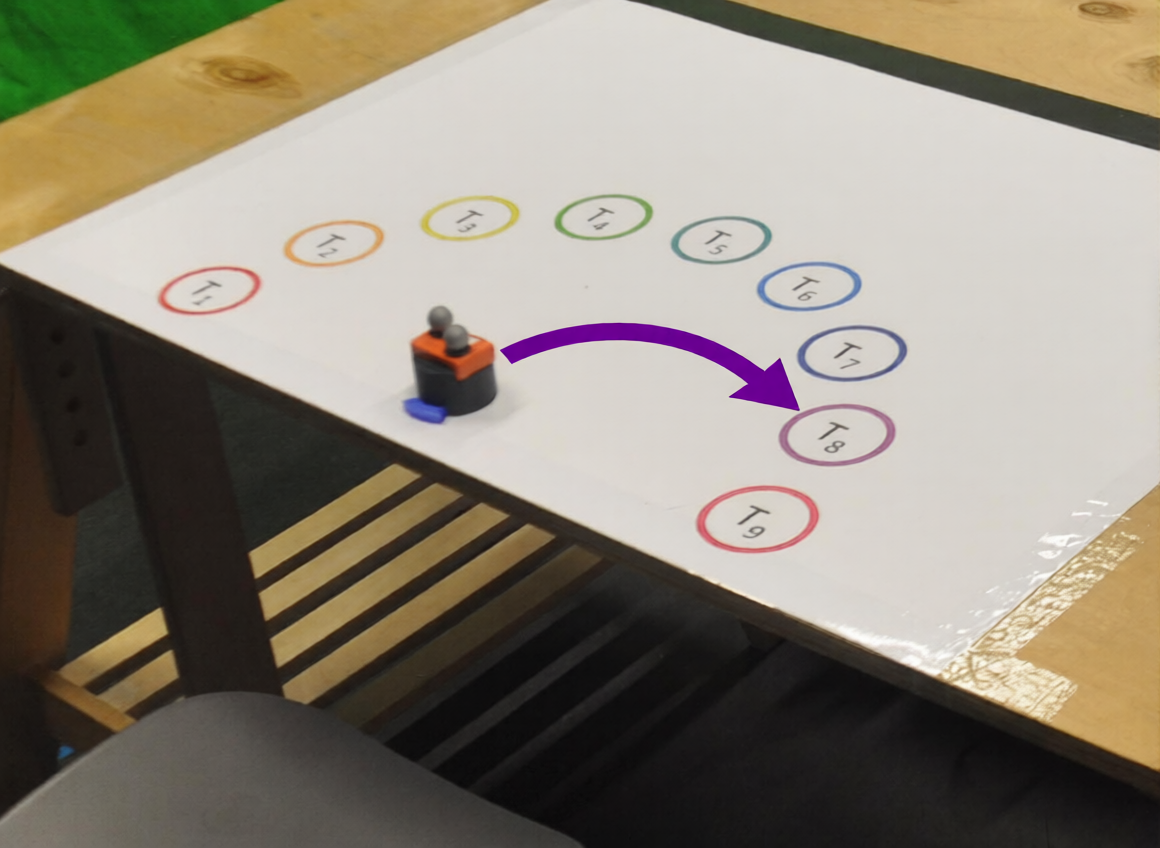}
		\captionof{figure}{Task set-up of capturing data to fit model}
		\label{fig:setup}
	\end{minipage}\hfill
	\begin{minipage}{.48\linewidth}
		\centering
		\includegraphics[width=0.85\linewidth]{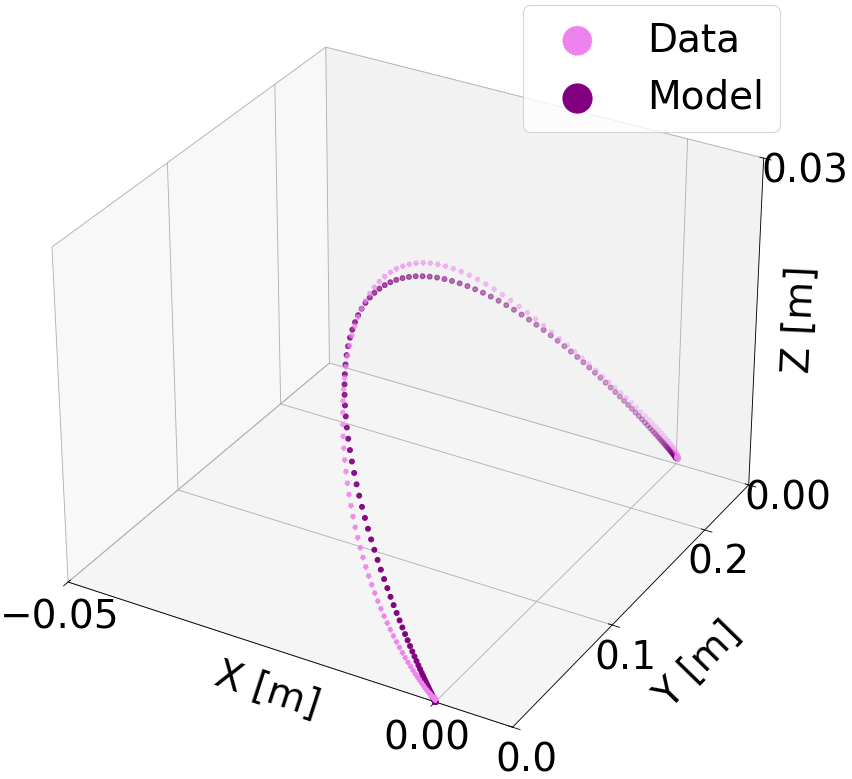}
		\captionof{figure}{Example path of a trial, captured and modelled}
		\label{fig:path}
	\end{minipage}\end{figure}

The proposed model is evaluated with the Ruhr Hand Motion Catalog\cite{Szi2025}, which consists of 31 human participants' center-out trajectories recorded during three-dimensional motion. An object is transported from a start location to one of nine target positions in randomized order while sitting. Per person, hand, and target, ten trials were recorded (\cref{fig:setup}).

Over the previous decades, several optimization-criterion-based approaches for modelling human movements were proposed, such as minimum jerk, minimum torque change, or minimum commanded torque change, for example. As we target to explicitly model task space motion, those techniques involving body or musculoskeletal dynamics were not appropriate for our purposes. To represent the curved nature of three-dimensional trajectories as in the present data, for minimizing jerk, intermediate points would have to be introduced in a decoupled minimum jerk model, considering the axes with differing parameters. Previously, we proposed a model to generate upper-limb movements by an attractor dynamics system, in which an ellipsoid-based representation of behavioral variables showed promising results\cite{bernstein21}. Approaching an angle-based attractor was conducted by an ellipsoidal coordinate transformation. However, this approach exposed high computational demands in data fitting and mainly applied to the phase between the extrema of the lift/descend velocity (\textit{travel phase}).

Speaking about such ellipsoidal structures in modelling, a less complex model describing point-to-point movements by conic paths showed the best fit in comparison to minimum jerk approaches in collaborative human-robot handovers \cite{ChanSheikholeslami}. However, no time dynamics were integrated in this model, so that no time trajectory comparison was possible. Here, we provide such integration by combining a path model of ellipse segments with slightly skewed, bell-shaped velocity profiles via a dynamical system.

\section{METHODS}
While the dataset provides data from two systems measured simultaneously, here we only use the optically motion-captured trajectories (captured at 250\,Hz). The velocities were calculated as finite difference derivatives. These data were fitted to our proposed model. In the following, the chosen modelling decisions are depicted. Besides general time-point-wise precision, we aimed at specifically reproducing certain variability criteria that we found significantly separating participant and direction in previous work\cite{analysis}.

\subsection{Elliptical Paths}
Making use of motion planarity, for each trial, the data points were projected onto the best-fitting movement plane, calculated by singular value decomposition. The projected points were then rotated to the tilted x-y plane for ellipse fitting.

Based on this, an elliptical fit could have been constructed by principal component analysis. However, as we imposed a common constraint on the starting location so that the ellipse segment must cover the coordinate origin, we made use of the general parametrization of a conic section, which reduces to five parameters due to the zero constraint. Then, instead of fitting by minimizing algebraic distance regarding the conic polynomial parameters (and imposing another constraint for elliptical shape), we applied a reduced approach of ``Numerically Stable Direct Least Squares Fitting'' \cite{fitzgibbon,numstab}.

\subsection{Velocity Profile}
To represent the targeted trajectories, the described path needs to be combined with a specific velocity profile. As previous work with the data showed, the velocity is mainly characterized by an overall bell-like shape, altered by a slight skew. A normalized velocity profile is later scaled by the maximum velocity. Tests showed that, while it can also be convincingly modelled by other shapes, high precision was reached by the shape of a skew-normal probability density function (PDF). Its course is determined by a variance broadness scale parameter and a shape parameter, imposing skewness. Notably, the shape of a log-normal PDF (modified to capture negative and positive skew) with only one parameter controlling shape and scale in parallel, yielded comparable results.

\subsection{Dynamical System}
The dynamics of the targeted velocity profile are incorporated into the trajectories: From arc length and the desired velocity profile, the time needed to trace the path is computed. A dynamical system is constructed with regard to a tracing angle $\phi$, describing the position on the ellipse over time. An ordinary differential equation is then defined as follows:
$$ \dot{\phi} = \frac{v(t)}{r^\prime(\phi)} $$ where $v(t)$ is the introduced velocity profile and $r^\prime(\phi)$ is the change of arc length per change of $\phi$ over time (determined using the parametric equation of the rotated ellipse). This is solved for $\phi(t)$ and transformed from ellipse to Cartesian coordinates for obtaining the final trajectory.

\section{RESULTS}
\begin{figure}
	\centering
		\centering
		\includegraphics[width=\linewidth]{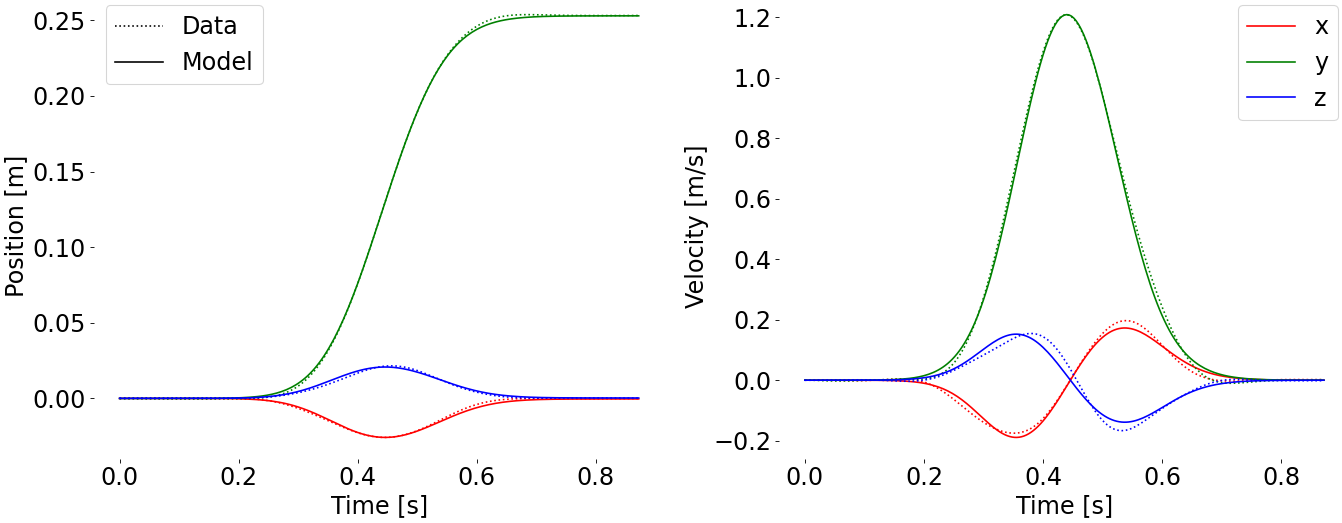}
		\caption{Original and modelled trajectory, example trial}
		\label{fig:courses}
\end{figure}

From the dataset, each trial's best-fit parameters were determined: rotation of the main movement plane in space, ellipse parameters, and properties of the velocity profile. The results of these fits are shown in \cref{tab_res} as mean absolute and root mean square error for position and velocity course as well as their standard deviations. \Cref{fig:courses} exemplarily illustrates one trial's trajectory fit by path and velocity time course. The corresponding modelled path is also shown in \cref{fig:path}.

\begin{table}
\caption{Fitting precision (all participants' mean $\pm$ st.dev.), per hand (left/right) and two velocity profiles}
\label{tab_res}
\begin{center}
\begin{tabular*}{\columnwidth}{ @{\extracolsep{\fill}} ccccc }
	\hline
	\hline
	Hand     & \multicolumn{2}{c}{Position [mm]} & \multicolumn{2}{c}{Velocity [cm/s]}\\
	and Velocity & MAE & RMSE & MAE & RMSE\\
	\hline
	 L, skew-normal & 1.7 $\pm$ 0.4 & 2.5 $\pm$ 0.5 & 2.5 $\pm$ 0.6 & 2.9 $\pm$ 0.7 \\
	 L, log-normal & 1.9 $\pm$ 0.4 & 2.7 $\pm$ 0.6 & 2.8 $\pm$ 0.7 & 3.2 $\pm$ 0.8 \\
	\hline
	 R, skew-normal &	1.6 $\pm$ 0.3 & 2.2 $\pm$ 0.4 & 2.4 $\pm$ 0.6 & 2.8 $\pm$ 0.8 \\
	 R, log-normal & 1.6 $\pm$ 0.2 & 2.3 $\pm$ 0.4 & 2.5 $\pm$ 0.7 & 3.0 $\pm$ 0.8 \\
	\hline
\end{tabular*}
\end{center}
\end{table}

\section{CONCLUSIONS}
We fitted the data of 31 healthy participants to our proposed model and could confirm its suitability for upper-limb transport movements with a high precision (millimeter-range). When generating data by the model for a 3D trajectory, 8--9 parameters (plane angle, 5 ellipse path parameters, 2--3 dynamics parameters) have to be specified.

The number of time-dynamics parameters depends on the chosen velocity profile, while both showed convincing results. In the model, the velocity profile can later be adapted to represent further details. So far, the model has only been tested for suitability in the given constrained task, but a generalization might also be applicable to trajectory data from other movement tasks or even differing parts of the body, which is subject to future work.

Our work will be extended by data from different stages of movement disorders, which can manifest in upper-limb transport trajectories. In particular, we plan a study with Parkinson's disease patients and will analyze potential deviations in the parameters and their variance when fitting the data to the proposed model, examining its adequacy for pathological motion.

With the presented data fitting being principally independent of the motion recording modality, the current study used optical motion capture data as a reference. When integrating the model into a potential real-time mobile diagnosis system, BCI, or robot, it has to be evaluated in terms of dependability with portable sensors. For this, the utilized dataset further provides IMU data. The model still has to prove its suitability in actual online, embedded applications, as it has only been applied in offline scenarios until now.

In a further publication, we conduct stochastic analyses and determine the variability of the parameters across trials, target directions, and persons. Also, we will analyze interpolation possibilities towards generalized directions between the specified targets. Based on this, we will expand the presented scheme to a generative model where the stochastic distributions of the model parameters are taken into account, and compare it to a state-of-the-art decoupled minimum jerk model. By this, stereotypical movements for a desired direction and person can be produced, representing idiosyncratic properties.

\bibliographystyle{./IEEEtran}

\end{document}